# A Scalable Optical Computing Architecture for Large Language Model Inference

Yuxuan Deng, Lu He[#], and Xiangdong Zhang*

*Key Laboratory of Advanced Optoelectronic Quantum Architecture and Measurements of Ministry of Education, Beijing Key Laboratory of Quantum Matter State Control and Ultra-Precision Measurement Technology, School of Physics, Beijing Institute of Technology, 100081 Beijing, China.*

* [#] *Correspondence to zhangxd@bit.edu.cn. and helu@bit.edu.cn.*

The high bandwidth and parallelism of light could accelerate large language model inference, provided that optical processors can handle large weight matrices, preserve numerical accuracy and reduce the time per token. Here we present a multichip optical computing architecture that uses wavelength-division multiplexing to share input activations across chips. We encode activation magnitudes once before splitting the light among chips. Each chip then determines the signs of its products independently. This decouples the number of input modulators from the number of output rows computed in parallel. The same array design accommodates every feed-forward projection in each of four Qwen models ranging from approximately 600 million to over 7 billion parameters. In simulations of Qwen3-0.6B, calibrating the readout range for each projection brings perplexity at 12-bit resolution to within 0.005 of the 16-bit floating-point (BF16) reference without retraining or fine-tuning. At a fixed modulator budget, sharing activations doubles output parallelism and, with fast readout and high input bandwidth, nearly halves the estimated time spent on feed-forward projections. These results illustrate how hybrid optoelectronic systems could scale to large generative models for language modelling, route planning and scientific data analysis.

## Introduction

Large language models (LLMs) can now plan complex tasks, help formulate scientific hypotheses and guide robotic decisions from multimodal inputs. These capabilities have made LLMs a foundation for embodied intelligence and research towards artificial general intelligence [1–4]. As deployment grows, inference is becoming a major source of computational demand alongside training. Larger models and more complex reasoning increase the work required per response, even as interactive applications and robotic control demand shorter response times. In single-sequence autoregressive decoding, generating each token requires access to a large fraction of the model parameters and a series of large matrix–vector multiplications [5]. In conventional electronic systems, memory and interconnect bandwidth have long grown more slowly than arithmetic throughput. As a result, greater computing capacity often translates into only modest gains in decoding speed [5,6].

The inherent parallelism and high bandwidth of light offer a way to address this bottleneck [7]. Optical matrix operations were first explored more than half a century ago [8]. Advances in silicon photonics and large-scale photonic integration have since renewed interest in this approach. Multiplexing across wavelengths and spatial channels [9] allows optical signals to distribute data and perform linear operations in parallel as they propagate and undergo modulation [10–13]. This combination offers the prospect of high throughput, low latency and energy-efficient computation. Inference on integrated photonic chips has progressed from shallow neural networks and individual convolutional layers to deep convolutional networks and Transformer models such as BERT [14–16].

Extending these capabilities to LLM inference poses three challenges. First, the weight matrix of a single linear layer can far exceed what an integrated optical core can process in one pass. Scaling up the computation typically requires more hardware and a more complex system. Second, physical noise and finite readout resolution limit the precision of analogue optical computation [17]. Errors can propagate through successive layers [18] and, in autoregressive generation, a change in one token can alter the entire sequence that follows. Hardware-aware training can mitigate these errors [19], but retraining or fine-tuning a large pretrained model for each hardware platform remains costly. Third, the time spent moving data and converting signals between the optical and electronic domains can offset the gains from parallel optical computation, limiting the improvement in end-to-end inference speed [20,21].

Here we present a multichip wavelength-division multiplexed (WDM) architecture that decouples input encoding from output parallelism by sharing activations across chips. We map all feed-forward projections of four Qwen models spanning 0.6B to 7B parameters [22,23] onto the same optical array design. Numerical simulations of Qwen3-0.6B show that calibrated 12-bit readout preserves inference performance close to that of the digital reference without retraining or fine-tuning. At a fixed modulator budget, sharing activations doubles the number of output rows computed in parallel and, with fast readout and high input bandwidth, can nearly halve the time spent on feed-forward projections. The key to scaling the array is that every output row of a linear projection uses the same input vector. Optical broadcast lets us exploit that reuse across chips.

# Results

## 1. Sharing activations across chips for signed computation

We map the linear projections of the feed-forward network in every decoder layer onto an optical array. In the Transformer architecture widely used in LLMs [24], self-attention combines information across tokens, whereas the feed-forward network transforms each token independently. The attention scores depend on the input sequence. The feed-forward projections, by contrast, use fixed pretrained weights that can be partitioned and assigned to the array before inference.

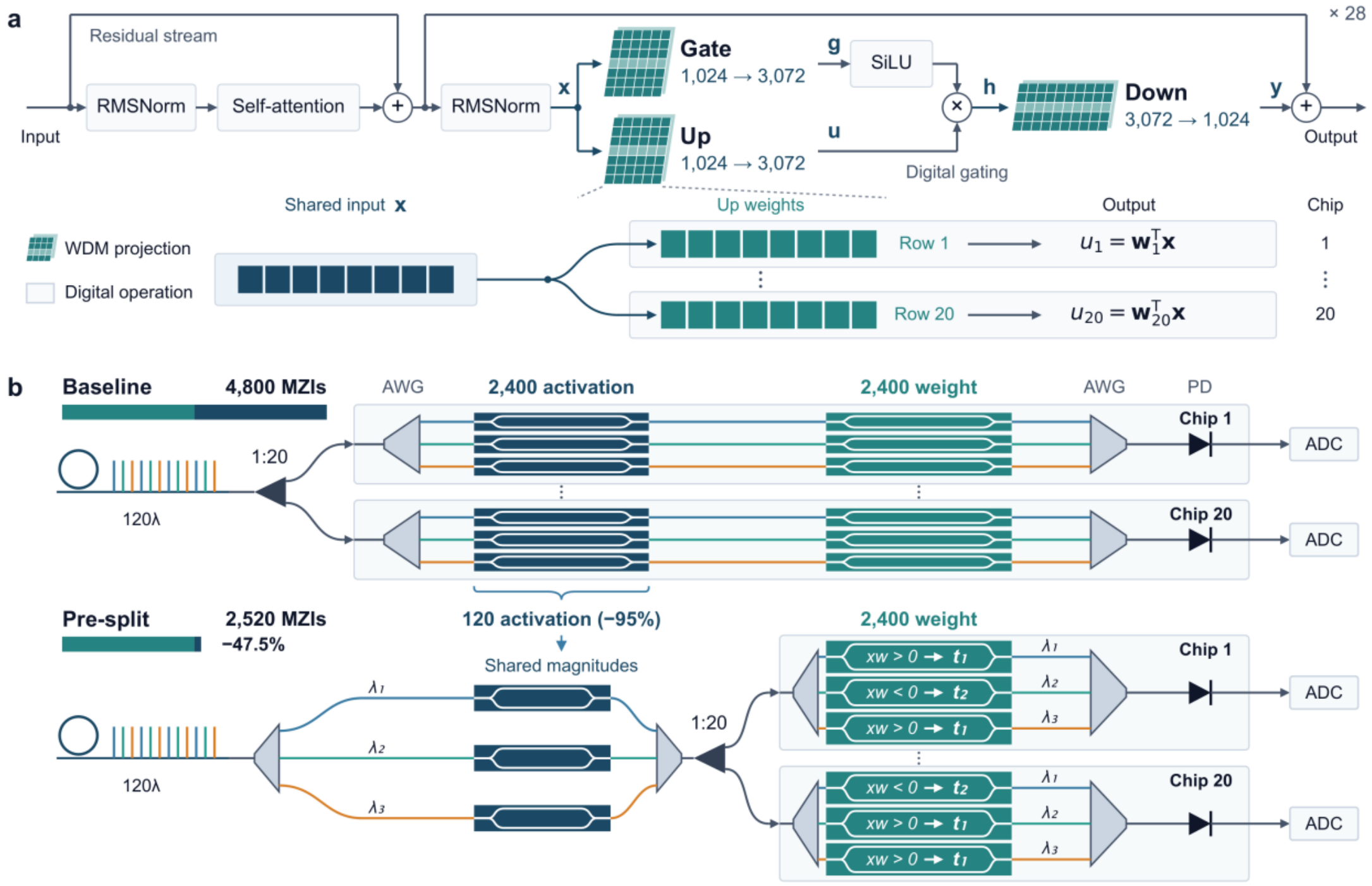

**Figure 1. Sharing activations in a multichip WDM array.** a, A decoder layer of Qwen3-0.6B. The optical array computes the Gate, Up and Down projections. The expanded view of the Up projection shows how different chips take the inner product of the same input vector with different weight rows. b, Independent modulation after splitting (top) and shared modulation before splitting (bottom). Bars give the numbers of Mach–Zehnder interferometers (MZIs) used for activations (dark blue) and weights (teal) with 20 chips and 120 wavelengths. The detector reads the sum of positive products in slot $t_1$ and the sum of the magnitudes of negative products in slot $t_2$.

Figure 1a illustrates how the optical array operates within a Transformer decoder layer. Adding the self-attention output to the layer input and normalizing the result gives the vector $\mathbf{x}$ shared by the Gate and Up projections. These two optical projections expand $\mathbf{x}$ into higher-dimensional vectors $\mathbf{g}$ and $\mathbf{u}$, respectively. The electronic processor applies the sigmoid linear unit (SiLU) activation to $\mathbf{g}$ and multiplies the result element by element by $\mathbf{u}$ to form the gated vector $\mathbf{h}$. The optical Down projection restores the original dimension, and the electronic processor adds its output $\mathbf{y}$ to the residual stream.

The expanded view of the Up projection in Fig. 1a highlights an opportunity for data reuse. Every row of the weight matrix acts on the same vector $\mathbf{x}$ to produce one component of $\mathbf{u}$. We group output rows by the number of chips and partition the input vector into blocks by the number of wavelengths. Each chip processes one row in a group, and each wavelength carries one element of a block. In the conventional design at the top of Fig. 1b, a passive splitter distributes the frequency comb generated by a laser-pumped microresonator to the chips. Each chip then modulates the light first with the activations and then with its weights. Although the weights differ across chips, every chip encodes the same input block.

A passive splitter preserves the modulation carried by the light. We therefore move activation modulation upstream of the splitter, allowing all chips to share one bank of modulators. In the lower panel of Fig. 1b, an arrayed waveguide grating (AWG) separates the comb lines. A shared bank of Mach–Zehnder interferometers (MZIs) encodes the normalized magnitude of each input element in the intensity of its corresponding line. The lines are recombined and split among the chips, each of which receives the same encoded block. On each chip, the wavelengths are separated, independently weighted by local MZIs and recombined. A single photodetector integrates the resulting optical power.

For 20 chips and 120 wavelengths, sharing activations reduces the number of activation MZIs from 2,400 to 120, a 95% reduction. The number of weight MZIs is unchanged. The total thus falls from 4,800 to 2,520, a reduction of 47.5%. At a fixed wavelength count, adding parallel output rows requires no additional activation modulators.

Optical intensity is non-negative [25], yet the same input element can contribute a positive product on one chip and a negative product on another. We separate the encoding of activation magnitudes from the determination of product signs. The shared modulators encode magnitudes before the split, while each chip determines the signs locally. In the lower panel of Fig. 1b, the input intensity on each chip remains constant over two consecutive time slots. Each chip compares the electronically distributed activation signs with its local weight signs. For matching signs, the weight MZI applies the normalized weight magnitude in slot $t_1$. For opposite signs, it applies the magnitude in slot $t_2$. The transmission is set to zero in the other slot. At wavelength $\lambda_1$, for example, chips 1 and 20 receive the same activation but apply their weights in slots $t_1$ and $t_2$, respectively. The same input thus contributes to a positive sum on one chip and a negative sum on the other.

With this time-division scheme, a single detector on each chip reads out both the sum of positive products and the sum of the magnitudes of negative products. For row $j$ and input block $b$, digitizing the two readings and normalizing their gains gives $\hat{P}_{jb}$ and $\hat{N}_{jb}$, respectively. Under an ideal linear transfer function, the digital processor subtracts the two partial sums, restores the scale of each block and accumulates the results to obtain the following expression for component $j$ of the Up projection

$$
\begin{gathered}
\hat{P}_{jb} = \sum_{d \in \mathcal{I}_b,\, x_d w_{jd} > 0} \frac{|x_d w_{jd}|}{s_b^x s_{jb}^w}, \qquad \hat{N}_{jb} = \sum_{d \in \mathcal{I}_b,\, x_d w_{jd} < 0} \frac{|x_d w_{jd}|}{s_b^x s_{jb}^w}, \\
u_j = \sum_b s_b^x \, s_{jb}^w \left( \hat{P}_{jb} - \hat{N}_{jb} \right) = \sum_d w_{jd} \, x_d.
\end{gathered}
\tag{1}
$$

where $\mathcal{I}_b$ is the set of input indices in block $b$, and $s_b^x$ and $s_{jb}^w$ are the maximum absolute values of the inputs and the corresponding row weights in that block, respectively.

The same operation implements the Gate and Down projections. Partitioning matrices of different dimensions into blocks allows one array to execute all feed-forward projections in succession. In our hybrid inference simulations, we map all 84 projections across the 28 decoder layers of Qwen3-0.6B onto an array of 20 chips and 120 wavelengths. Optical broadcast thus turns the reuse of an input vector across matrix rows into a means of scaling signed computation across chips. The number of input encoders stays fixed as output parallelism grows, and the ideal operation remains mathematically equivalent to the signed matrix–vector product.

## 2. Readout range and numerical fidelity

Digitizing the optical readout at finite resolution introduces quantization error. In Qwen3-0.6B, these errors can accumulate across 28 decoder layers and affect both next-token prediction and autoregressive generation. To isolate the effects of quantization, we first simulated inference without adding optical link noise.

Qwen3-0.6B uses only a fraction of the available readout range. Figure 2a gives the largest normalized readings for the Gate, Up and Down projections in each layer on calibration samples from WikiText-2 [26]. With 120 wavelengths, the theoretical upper bound is 120. Yet the maxima across the 84 projections ranged from just 9.58 to 41.06. Even the largest occupied only about a third of the full range, and it was 4.3 times the smallest. A single full-scale setting therefore left most levels of the analogue-to-digital converter (ADC) unused on these samples.

We set the upper limit for each projection to the largest reading observed across both time slots during calibration. This reduced the quantization step without increasing the ADC bit depth. At 12 bits, calibration reduced both the local error and the error accumulated through the network for every one of the 84 projections. The median propagated error fell from 6.50% to 1.08% (Supplementary Note 1 and Supplementary Fig. S1).

The improvement carried over to token prediction and generation. At every bit depth tested, calibration increased the fraction of positions at which the most probable next token matched the digital 32-bit floating-point (FP32) reference (Fig. 2b). At 12 bits, agreement rose from 92.3% to 97.6%, the same level achieved at 14 bits with full-range readout. We then generated 16 tokens greedily from each of 16 prompts at 12 bits. Figure 2c tracks how many continuations still matched the reference at every step. After 16 tokens, calibration raised the fraction of exact matches from 25% (4/16) to 75% (12/16).

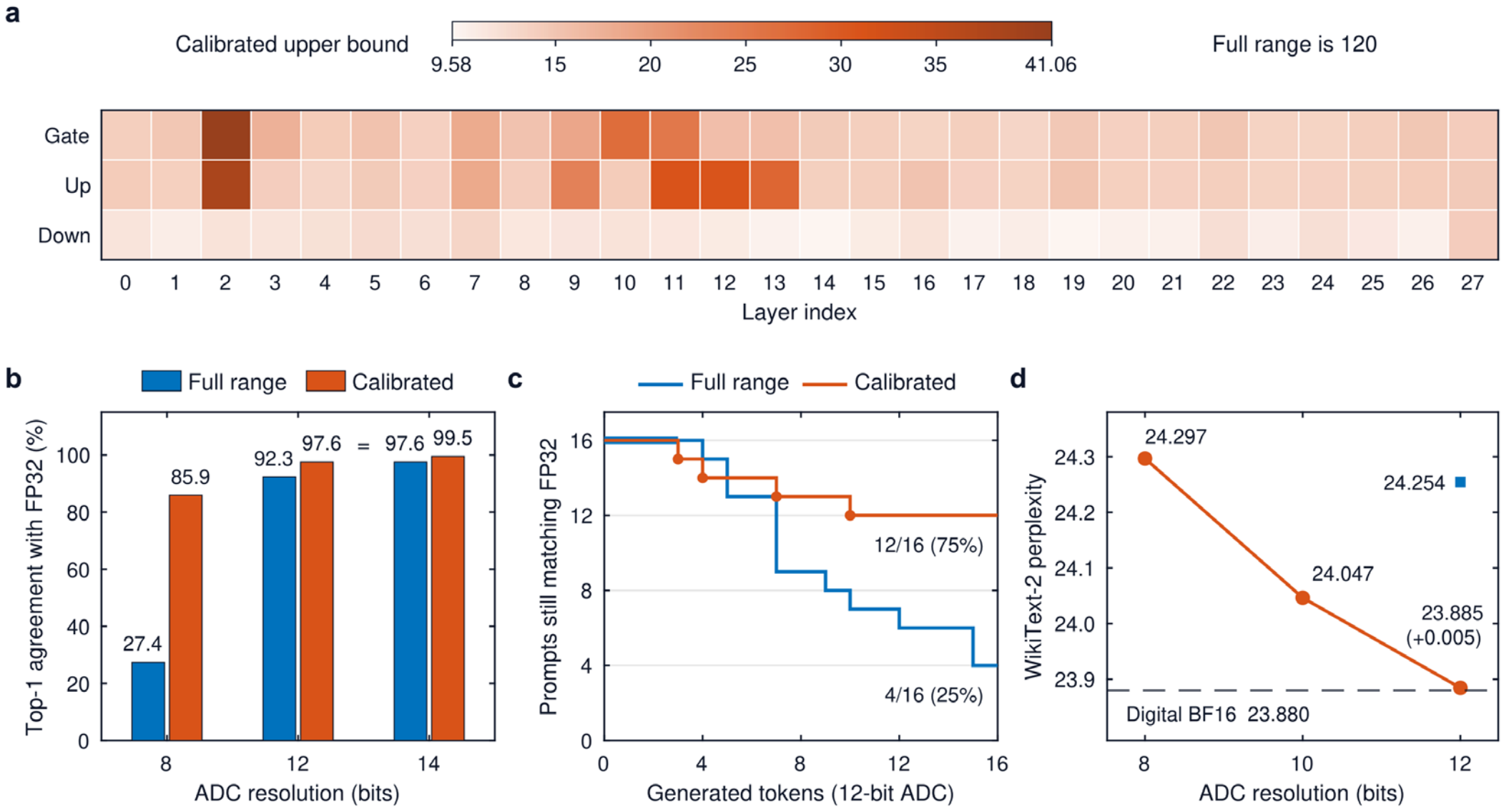

**Figure 2. Effect of readout range on inference fidelity in Qwen3-0.6B.** a, Calibrated upper limits for the Gate, Up and Down projections in all 28 layers. b, Fraction of 624 prediction positions at which the top-ranked token matches FP32. c, Number of continuations from 16 prompts that match FP32 token for token up to each generation step at 12 bits. d, Simulated perplexity on the full WikiText-2 test set. Orange circles denote validation-set calibration, the blue square denotes full-range 12-bit readout and the dashed line marks the BF16 reference.

To assess language modelling performance, we calibrated the projections on separate samples from the WikiText-2 validation set and held the ranges fixed throughout evaluation on the full test set. At 12 bits, calibration reduced Qwen3-0.6B perplexity from 24.254 to 23.885, just 0.005 above the digital bfloat16 (BF16) reference of 23.880 (Fig. 2d). In a separate sensitivity analysis, multiplicative Gaussian perturbations with a relative standard deviation of 2% applied to the weights of all feed-forward projections increased perplexity by less than 1% relative to the unperturbed model (Supplementary Note 2). Matching the readout range to each projection thus preserved language modelling performance at 12 bits without the cost of hardware-specific retraining or fine-tuning.

## 3. Downstream tasks and scientific data analysis

We next tested whether the same calibration transferred to knowledge-based questions, mathematical reasoning, route planning and scientific data analysis. All simulations used 12-bit readout and the projection ranges determined on the WikiText-2 validation set, with no task-specific recalibration. We evaluated Qwen3-0.6B on three benchmarks. MMLU [27] tests knowledge and its application across 57 subjects, including mathematics, medicine and law. TruthfulQA [28] assesses the model’s ability to identify truthful answers using the MC1 and MC2 metrics. GSM8K [29] requires the model to extract quantitative relationships from word problems and solve them through multiple reasoning steps.

Across the three benchmarks, all four scores with calibrated 12-bit readout were within 0.8 percentage points of the BF16 reference (Fig. 3a, left). Similar scores can, however, mask differences in which questions the models answer correctly. We therefore compared their answers item by item. The two models selected the same answer on more than 97% of questions in both MMLU and TruthfulQA MC1. On GSM8K, which requires the model to generate a multistep solution, their final numerical answers agreed on 79.8% of problems. The distinction is particularly clear in the right panel of Fig. 3a. Relative to full-range 12-bit readout, calibration improved GSM8K accuracy by 0.30 percentage points and agreement with the BF16 reference by 12.81 percentage points.

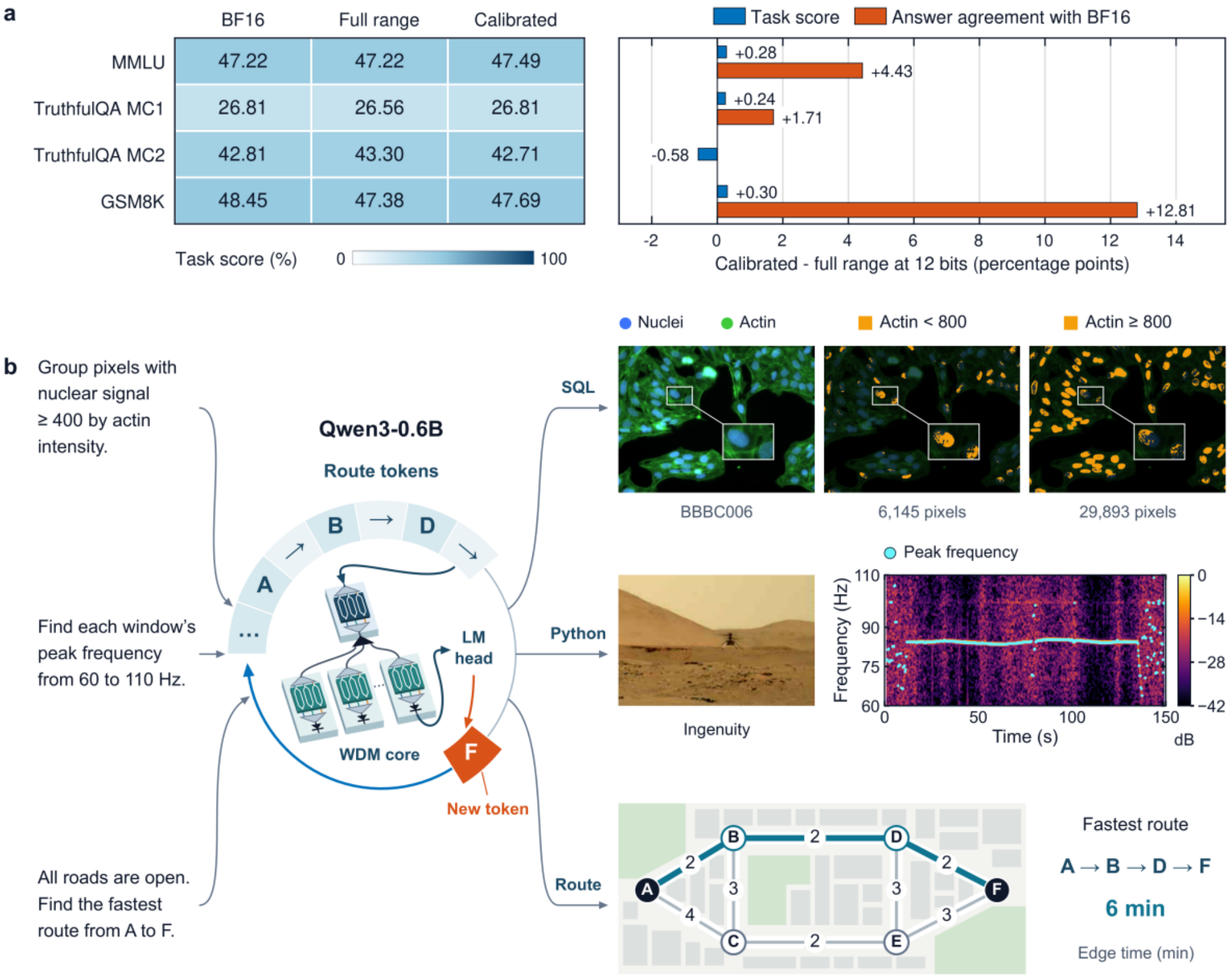

| | BF16 | Full range | Calibrated |
| --- | --- | --- | --- |
| MMLU | 47.22 | 47.22 | 47.49 |
| TruthfulQA MC1 | 26.81 | 26.56 | 26.81 |
| TruthfulQA MC2 | 42.81 | 43.30 | 42.71 |
| GSM8K | 48.45 | 47.38 | 47.69 |

**Figure 3. Task performance and examples of generation by Qwen3-0.6B.** a, Scores for BF16 and for full-range and calibrated 12-bit readout (left). Changes in task score (blue) and item-level agreement with BF16 (orange) are calculated by subtracting full-range values from calibrated values before rounding (right). b, Examples with calibrated 12-bit readout. Top, a BBBC006 micrograph and pixels selected by two SQL queries (orange) [32,33]. Middle, Ingenuity and a spectrogram of the enhanced recording of its fourth flight [36,37]. Cyan dots mark the peak frequencies extracted by the generated Python function in 1,481 windows. Bottom, the fastest route from A to F, with edge times in minutes. The central loop illustrates generation of the final route token F. Mars image cropped from NASA/JPL-Caltech/ASU/MSSS. Audio courtesy of NASA/JPL-Caltech/LANL/CNES/CNRS/ISAE-Supaero.

A route-planning example illustrates the role of the optical array at each step of autoregressive generation. We described the connections and travel times in the six-node network at the bottom of Fig. 3b in natural language and asked for the fastest route from A to F. The central loop in Fig. 3b traces the prediction of the final route token, F. At each step, the simulated array computes all feed-forward projections in every decoder layer. The electronic processor appends the new token to the sequence for the next prediction. With all roads open, the model returned A → B → D → F and a travel time of 6 minutes. Enumeration confirmed that this was the unique fastest route among the eight paths that visit no node twice (Supplementary Note 3).

The same generation process can turn natural-language instructions into executable programs. We used the resulting programs to analyse a fluorescence micrograph and an acoustic recording from Mars. To examine the spatial relationship between actin and cell nuclei [30,31], we selected a dual-channel fluorescence micrograph of U2OS cells from the BBBC006 dataset [32,33]. Given natural-language instructions, the model generated two SQL queries that grouped pixels with strong nuclear signals by actin fluorescence intensity. Of the 361,920 pixel records, the queries selected 6,145 pixels with lower actin intensity and 29,893 with higher intensity. Mapping these pixels back onto the micrograph reveals the spatial distribution of the two groups (Fig. 3b, top).

We also used a Python function generated by the hybrid model to analyse the rotor sound of the Ingenuity Mars helicopter, which has a characteristic spectral peak near 84 Hz [34,35]. The SuperCam microphone aboard the Perseverance rover recorded the sound during Ingenuity’s fourth flight [36]. NASA enhanced the signal near 84 Hz in the publicly released recording used here [37]. Following a natural-language instruction, the generated function identified the frequency of maximum power between 60 and 110 Hz in each time window. The trajectory in the middle panel of Fig. 3b shows that the peak fell between 83 and 85 Hz in 1,074 of the 1,481 windows.

Both SQL queries and the Python function matched the BF16 reference outputs token for token. When executed in external software, the programs returned 36,038 pixel coordinates and 1,481 peak frequencies, all of which matched independent calculations (Supplementary Note 3 and Supplementary Table S3). A single calibration thus supported knowledge-based question answering, multistep mathematical reasoning, route planning and code generation. By generating programs that operate on scientific data, the hybrid model connected natural-language instructions to verifiable analyses of images and sound.

## 4. Scaling the array and accelerating decoding

The projected decoding rate initially rose with chip count and then levelled off as weight delivery became the bottleneck. We estimated the single-sequence decoding rate of Qwen3-0.6B as the array grew from 1 to 50 chips. We assumed 120 wavelengths, an effective input bandwidth of 50 GB/s, a readout rate of 25 MS/s per detector and 5 ms per token for operations outside the feed-forward projections. The projected rate rose from 5.31 tokens/s with one chip to 62.10 tokens/s with 20 chips (Fig. 4a).

More chips reduce the number of sequential readout rounds per token. They also reduce the number of times the same activation vector must be transferred, as the upper panel of Fig. 4a shows. The volume of weight data per token, however, stays constant. With 20 chips, weights account for 95.2% of the total input traffic, and the rate at which they can be supplied largely determines decoding speed.

Splitting a fixed amount of optical power among more chips also reduces the power available to each branch [38]. Going from 20 to 50 chips improves the projected decoding rate by only 2.0%. Maintaining the same power per branch would require 2.5 times the total launch power, assuming uniform splitting and equal excess loss. At 120 wavelengths, the transition between computation-limited and bandwidth-limited operation spans 17 to 21 chips (Fig. 4b). With 20 chips, increasing the wavelength count from 120 to the maximum of 127 allowed by the assumed optical band leaves the projected rate unchanged at 62.10 tokens/s while reducing the nominal spectral margin from 0.763 to 0.063 THz (Supplementary Note 5). Balancing decoding speed, chip count, launch power and spectral margin, we chose 20 chips and 120 wavelengths as the reference configuration.

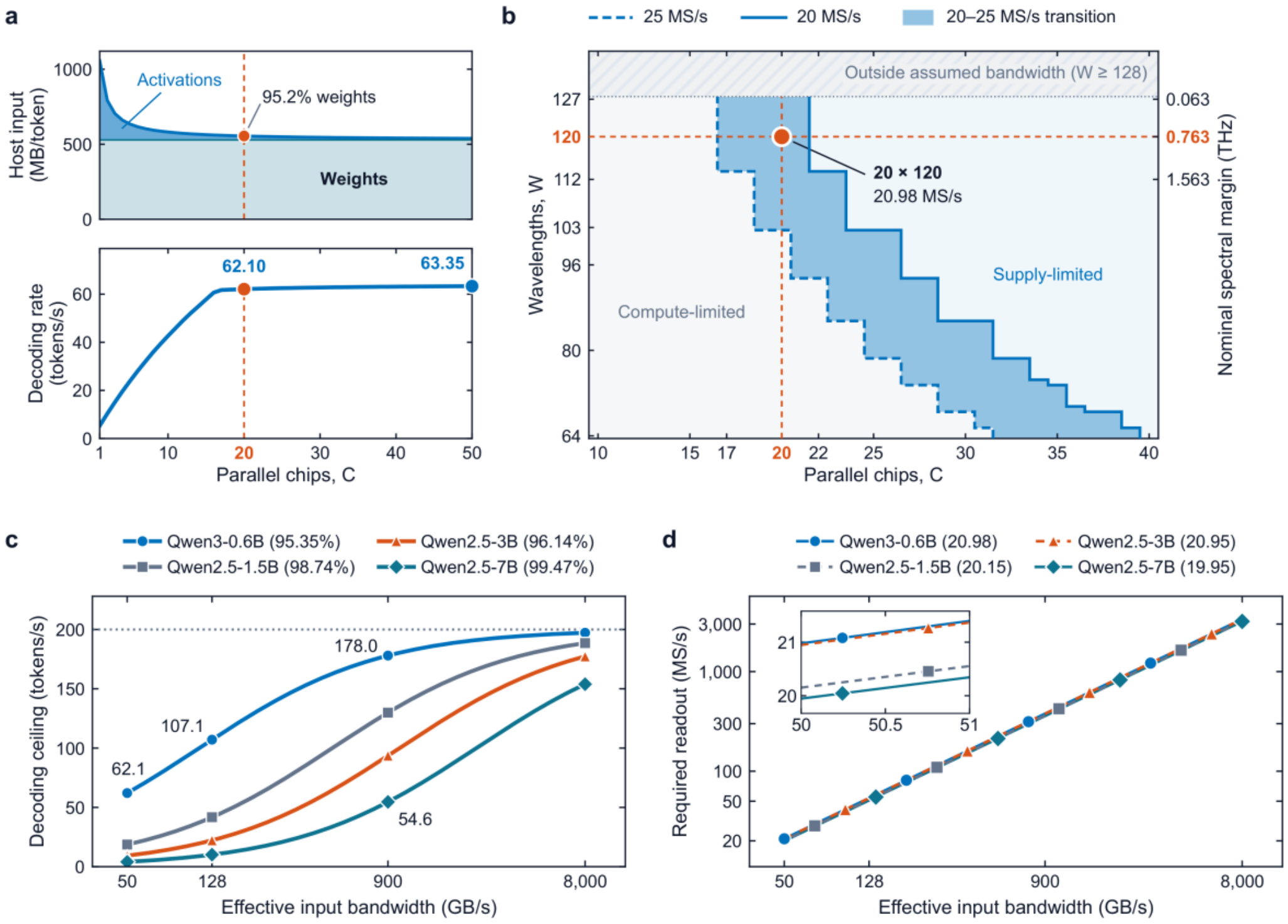

**Figure 4. Dependence of decoding speed on chip count and input bandwidth. Panels a and b use Qwen3-0.6B at 50 GB/s.** a, Weight and activation traffic per token (top) and projected decoding rate (bottom) for 120 wavelengths, 25 MS/s per detector and 5 ms per token outside the projections. b, Computation-limited and bandwidth-limited regimes for an assumed usable band of 1525–1630 nm and a comb spacing of 100 GHz. The right axis gives the nominal spectral margin. The hatched region requires more bandwidth than is available (≥128 wavelengths). In the blue band, the minimum required readout rate per detector exceeds 20 MS/s and is at most 25 MS/s. The orange dot marks 20 chips and 120 wavelengths. c, Projected decoding ceilings for four models in this configuration. Parentheses give geometric array utilization. The dotted line marks the ceiling imposed by the 5 ms non-projection latency. d, Minimum per-detector readout rate at which all projections are bandwidth-limited. Parentheses give values at 50 GB/s. The inset expands the 50–51 GB/s interval on linear axes.

By changing only the input blocks and output row groups, we mapped all feed-forward projections of Qwen3-0.6B, Qwen2.5-1.5B, Qwen2.5-3B and Qwen2.5-7B onto the same array.

Figure 4c compares their projected decoding rates as a function of input bandwidth. Geometric utilization, the fraction of available weight positions across all blocks occupied by valid weights, exceeded 95% for all four models and reached 99.47% for Qwen2.5-7B. At a given bandwidth, larger models require more weight transfers and consequently decode more slowly.

The number of rounds each detector must complete per token increases by a factor of 20.7 from Qwen3-0.6B to Qwen2.5-7B. The volume of weight data increases in nearly the same proportion, leaving correspondingly more time for readout while the weights are transferred. The required detector readout rate therefore changes little with model size at a fixed input bandwidth. At 50 GB/s, the minimum rates needed to exploit the available bandwidth span just 19.95–20.98 MS/s across the four models (Fig. 4d).

To determine how the optical power per branch affects inference fidelity, we simulated the optical link for Qwen3-0.6B at 25 MS/s. At a fixed total launch power of 1.2 mW, increasing the number of branches from 2 to 20 cuts the power per branch by a factor of ten. Receiver noise rapidly becomes the dominant contribution to readout noise (Fig. 5a). Mean perplexity on a subset of WikiText-2 rose from 24.47 to 155.90. Raising the launch power to 12 mW for 20 branches restored the power per branch to that of the two-branch configuration. The two configurations then gave the same mean perplexity of 24.47 (Fig. 5b). On the full test set, the same power adjustment reduced perplexity for 20 branches from 150.06 to 24.33, close to the BF16 reference of 23.88 (Fig. 5c).

Higher input bandwidth calls for faster readout of each block. Increasing the readout rate per detector from 25 to 250 MS/s shortened the integration time per slot from 20 to 2 ns. With 20 branches and a launch power of 12 mW, simulated perplexity on the full test set rose from 24.33 to 27.87. Increasing the launch power to 120 mW restored the incident energy per slot and brought perplexity down to 23.93 (Supplementary Table S5).

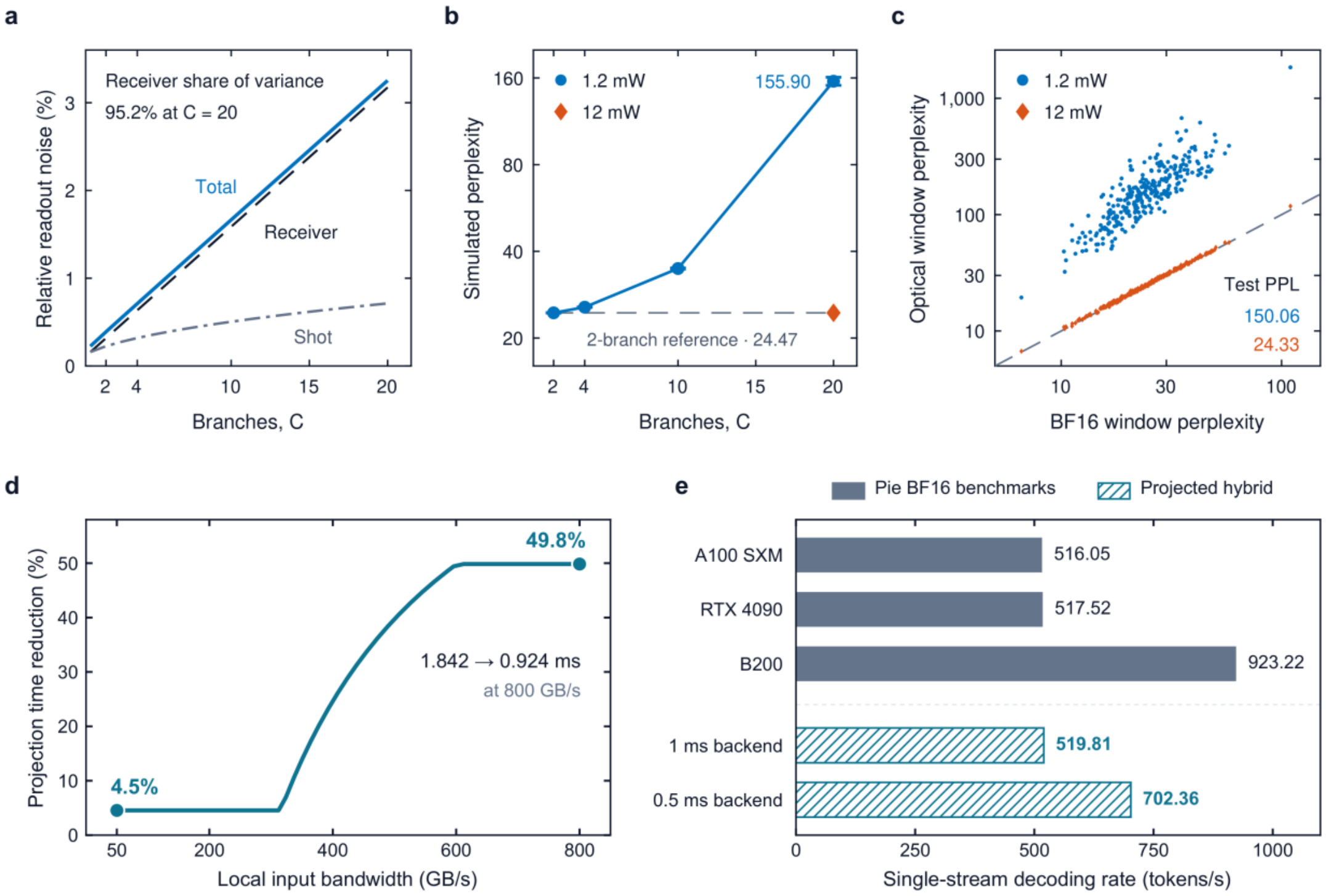

**Figure 5. Optical splitting, readout noise and projected decoding performance. All panels use Qwen3-0.6B and 120 wavelengths. Powers refer to the total launch power before splitting. The readout rate per detector is 25 MS/s in a–c and 250 MS/s in d and e.** a, Relative standard deviation of a single-slot reading at 1.2 mW and a normalized partial sum of 3.15. Solid, dashed and dash-dotted curves denote total, receiver and shot noise, respectively. b, Simulated perplexity over 16 WikiText-2 windows. Blue points and error bars give the mean and sample standard deviation of three simulations. The orange diamond and dashed line correspond to equal power per branch. c, Simulated versus BF16 perplexity for 293 test windows with 20 branches. The dashed line denotes equality. Values at lower right give full-test-set perplexity. d, Reduction in feed-forward projection time per token for shared activations (20 rows) relative to independent modulation (10 rows), with the same limit of 2,520 MZIs and equal power per branch. e, Single-sequence decoding rates. Solid bars show single-GPU BF16 benchmarks from Pie [39]. Hatched bars give projections at 800 GB/s with 1 ms or 0.5 ms per token outside the feed-forward projections.

Sharing activations frees modulators for the weights. At 120 wavelengths, each additional output row in the independent design requires a bank of activation modulators and a bank of weight modulators. The shared design requires only the latter. Under the same limit of 2,520 MZIs, the array can therefore compute 20 rows in parallel instead of 10. To maintain equal power per branch, we set the total launch power to 60 mW for independent modulation and 120 mW for shared modulation (Supplementary Table S7).

How much time this doubling saves depends on the input bandwidth (Fig. 5d). At 250 MS/s per detector, assuming full overlap of data transfer and optical computation within each projection, weight delivery remains the main bottleneck at 50 GB/s. Sharing activations then reduces projection time by just 4.5%. At 800 GB/s, the number of readout rounds sets the projection time, and sharing activations cuts it from 1.842 to 0.924 ms per token, a reduction of 49.8%.

This saving changes the time available for the rest of the decoder. The single-GPU BF16 rate of 517.52 tokens/s reported by Pie for an RTX 4090 [39] corresponds to about 1.93 ms per token. To match that rate at 800 GB/s and 250 MS/s with full overlap, independent modulation would leave only about 0.09 ms for self-attention, other digital operations, data exchange and synchronization. Sharing activations increases that allowance to 1.01 ms.

Figure 5e places these estimates alongside single-GPU benchmarks. With full overlap and 1 ms per token for the digital backend, the shared architecture is projected to reach 520 tokens/s, close to the A100 SXM and RTX 4090 benchmarks. With a 0.5 ms backend, the projected rate depends strongly on scheduling. It is 472 tokens/s if data transfer and optical computation run in sequence and 702 tokens/s if they overlap fully. The latter is 35.7% above the RTX 4090 benchmark (Supplementary Note 5 and Supplementary Table S8). By shortening the projections, activation sharing relaxes the latency requirement on the digital backend, allowing the parallelism of the optical array to benefit token generation.

## Summary

We have proposed and evaluated a multichip WDM architecture that exploits a simple property of optical broadcast. Splitting the light preserves the modulation that encodes each activation magnitude, while the sign of its product with a weight can be determined locally. A single bank of activation modulators can therefore serve a growing number of output rows while preserving the mathematical equivalence of the signed operation. With a separately calibrated readout range for each projection, simulated Qwen3-0.6B inference at 12 bits yielded a perplexity only 0.005 above the BF16 reference without retraining or fine-tuning. Scores on MMLU, TruthfulQA and GSM8K remained close to the digital reference, and the generated SQL queries and Python function matched it token for token. All feed-forward projections of four Qwen models spanning 0.6B to 7B parameters mapped onto the same array with geometric utilization above 95%. In the 20-chip, 120-wavelength configuration, sharing activations doubled output parallelism at a fixed modulator budget. With 800 GB/s input bandwidth, 250 MS/s readout and full overlap, the projected time per token for feed-forward projections fell by 49.8%, from 1.842 to 0.924 ms, leaving more time for the digital backend. We envision hybrid optoelectronic systems in which the same optical array serves a range of generative models, preserving inference accuracy without hardware-specific retraining while reducing the time spent on their largest linear operations. Fabricating and integrating such a system will be essential to establish how link noise, available launch power and readout speed constrain performance as models grow.

## Methods

### 1. Model mapping and numerical simulation

We analysed array mapping and timing for four pretrained models, Qwen3-0.6B, Qwen2.5-1.5B, Qwen2.5-3B and Qwen2.5-7B. For the hybrid inference simulations, we used Qwen3-0.6B (revision c1899de2). This model has a hidden dimension of 1,024 and an intermediate feed-forward dimension of 3,072. We kept the pretrained parameters fixed. The optical array implements the Gate, Up and Down projections in each decoder layer, covering 84 projections across 28 layers. Self-attention, nonlinear activations and residual additions are performed digitally. The reference array comprises $C = 20$ parallel chips and $W = 120$ wavelengths.

For projection $p$, the weight matrix has dimensions $m_p \times k_p$, where $m_p$ and $k_p$ are the output and input dimensions, respectively. The array processes $C$ output rows and $W$ input elements at a time. We divide the matrix into $\lceil m_p/C \rceil$ row groups and partition the input vector and each weight row into $\lceil k_p/W \rceil$ blocks, padding the last group or block with zeros as needed. If either the input block or its corresponding weight block contains only zeros, we skip normalization and set its contribution to the inner product to zero.

For the short-text evaluation and 16-step greedy generation, we separated the positive and negative components of the normalized inputs and weights and computed the two partial sums using equation (1). For the full WikiText-2 test set, downstream benchmarks and application examples, we used an algebraically equivalent formulation. For row $j$ and input block $b$, we computed the inner product $D_{jb}$ of the inputs and weights and the inner product $A_{jb}$ of their absolute values. The normalized partial sums for the two slots are then given by

$$
\begin{aligned}
D_{jb} &= \sum_{d \in \mathcal{I}_b} x_d \, w_{jd}, & A_{jb} &= \sum_{d \in \mathcal{I}_b} |x_d||w_{jd}|, \\
\widehat{P}_{jb} &= \frac{A_{jb} + D_{jb}}{2 s_b^x s_{jb}^w}, & \widehat{N}_{jb} &= \frac{A_{jb} - D_{jb}}{2 s_b^x s_{jb}^w}.
\end{aligned}
\tag{2}
$$

We quantized the partial sums separately and digitally subtracted the two readings for each block. Multiplying the difference by $s_b^x s_{jb}^w$ restored the scale before accumulation across blocks to obtain output component $j$. The quantized readout simulations used BF16 inputs and weights with FP32 accumulation.

## 2. Readout quantization and range calibration

For projection $p$, let $n$ denote the ADC bit depth and $h_p$ the upper limit of its readout range. We applied uniform quantization separately to each normalized partial sum $v \in \{\widehat{P}_{jb}, \widehat{N}_{jb}\}$ according to

$$
\Delta_p = \frac{h_p}{2^n - 1}, \qquad Q_n(v; h_p) = \Delta_p \, \mathrm{round}\left(\frac{\mathrm{clip}(v, 0, h_p)}{\Delta_p}\right). \tag{3}
$$

Here $\Delta_p$ is the quantization step. Full-range readout uses $h_p = W = 120$ for every projection. For calibrated readout, we set $h_p$ to the maximum normalized reading for that projection over all calibration positions, output rows, input blocks and both time slots in an unquantized forward pass.

For the short-text evaluation and 16-step greedy generation, we sampled 16 articles at regular intervals from the raw WikiText-2 test set. We took 40 tokens from each article without adding special tokens and used the first 39 input positions of each excerpt for calibration, giving 624 positions in total. The calibration and evaluation articles were disjoint.

For the full test set, downstream benchmarks, application examples and optical link noise simulations, we calibrated on the first four consecutive windows of the raw WikiText-2 validation set. Each window contained 1,024 input positions, giving 4,096 positions in total. We held the resulting ranges fixed for all subsequent evaluations. Supplementary Note 1, Supplementary Fig. S1 and Supplementary Data 1 report the ranges and errors for individual projections.

## 3. Language modelling and downstream evaluation

We evaluated language modelling on WikiText-2. Over $N$ prediction positions, we defined top-1 next-token agreement as

$$\mathcal{A} = \frac{1}{N} \sum_{i=1}^{N} \mathbf{1}\left[\underset{v}{\arg\max}\, \hat{p}_i(v) = \underset{v}{\arg\max}\, p_i(v)\right], \tag{4}$$

where $\hat{p}_i(v)$ and $p_i(v)$ are the probabilities assigned by the hybrid simulation and the digital reference, respectively, at position $i$ to token $v$ given the same context. For the short-text evaluation, we used a separate set of 16 excerpts of 40 tokens each, giving 624 prediction positions, with the digital FP32 model as the reference. For autoregressive generation, we used the first 24 tokens of each excerpt as the prompt, greedily generated 16 tokens and counted the continuations that matched the reference exactly.

We computed perplexity on the full WikiText-2 test set by exponentiating the mean negative log-likelihood over all 299,077 target tokens. The digital BF16 model served as the reference for the full test set and downstream benchmarks. For MMLU, we selected answers from the predicted probabilities of the option tokens and weighted all questions equally. For TruthfulQA, we used the cumulative log-likelihoods of candidate answers to calculate MC1 accuracy and the normalized probability mass assigned to true answers (MC2). For GSM8K, we scored an answer as correct if the final numerical value exactly matched the ground truth. Item-level agreement is the fraction of questions for which the simulation and reference selected the same option on MMLU or TruthfulQA MC1, or returned the same numerical answer on GSM8K. Supplementary Note 1 and Supplementary Table S1 detail the evaluation settings.

## 4. Route planning and scientific data analysis

We simulated all application examples on a CPU with calibrated 12-bit readout, thinking mode disabled and greedy decoding. For the scientific data tasks, we supplied identical input tokens to the digital BF16 reference and the hybrid model and compared their output sequences token by token through the first termination token. We executed the generated programs in external software and independently verified their results (Supplementary Note 3, Supplementary Table S3 and Supplementary Code 1).

**Route planning.** We represented the six-node road network as an undirected graph with travel times as edge weights. For each set of road conditions, we enumerated all simple paths from A to F by depth-first search and summed the edge times to verify the route and duration returned by the model.

**Fluorescence microscopy.** We used the best-focus plane (z16) of the first field of view in well A02 of BBBC006v1, an image of $520 \times 696$ pixels. We stored each pixel’s coordinates and raw nuclear and actin fluorescence intensities in a SQLite table. Both queries required a nuclear intensity of at least 400. One selected actin intensities below 800 and the other selected intensities of 800 or above. We checked each returned coordinate against the result of applying the thresholds directly to the original image.

**Rotor sound analysis.** We averaged the two channels of the 48 kHz recording and downsampled the result to 600 Hz. We estimated the power spectral density using 2 s Hann windows with 95% overlap and a 2,048-point fast Fourier transform. For each window, we compared the frequency returned by the generated Python function with an independent search for the maximum power in the 60–110 Hz band.

## 5. Optical link and readout noise model

We assumed equal launch power across wavelengths, linear photodetection, negligible interchannel crosstalk and receiver filtering of optical beat terms. To account for the finite extinction ratios of both MZI stages, we define the normalized activation and weight magnitudes as $a_d = |x_d|/s_b^x$ and $\bar{w}_{jd} = |w_{jd}|/s_{jb}^w$, respectively. The binary mask takes the value $m_{jd} = 1$ when the input and weight have the same sign and 0 otherwise, with zero classified as non-negative. The MZI intensity transmission and the normalized optical partial sums in the two slots are given by

$$
\begin{aligned}
T(z) &= \epsilon + (1 - \epsilon)z, \qquad \epsilon = 10^{-\mathrm{ER}/10}, \\
v_{jb}^{(+)} &= \sum_{d \in \mathcal{I}_b} T(a_d)T(\bar{w}_{jd}m_{jd}), \\
v_{jb}^{(-)} &= \sum_{d \in \mathcal{I}_b} T(a_d)T\left[\bar{w}_{jd}(1 - m_{jd})\right].
\end{aligned}
\tag{5}
$$

Here $\mathrm{ER}$ is the extinction ratio in decibels. The sums include all $W$ wavelength channels, accounting for residual transmission through inactive and zero-padded channels.

Let $P_{\text{tot}}$ denote the total launch power before splitting and $L_{\text{ex}}$ the optical loss in excess of ideal splitting. At unit transmission, the mean number of photoelectrons $N_0$ generated by one wavelength at each branch detector in one slot and the standard deviation $\sigma_{\text{rx}}$ of the equivalent electron count due to receiver noise are

$$
\begin{aligned}
N_0 &= \frac{\eta_{\text{qe}} P_{\text{tot}} \lambda \tau_{\text{int}}}{CWhc} \, 10^{-L_{\text{ex}}/10}, \\
\sigma_{\text{rx}} &= \frac{i_n}{q} \sqrt{\frac{\tau_{\text{int}}}{2}}.
\end{aligned}
\tag{6}
$$

Here $\eta_{\text{qe}}$ is the detector quantum efficiency, $\lambda$ is the representative wavelength, $\tau_{\text{int}}$ is the integration time per slot and $i_n$ is the one-sided amplitude spectral density of the white current noise at the receiver input. The constants $h$, $c$ and $q$ denote Planck’s constant, the speed of light in vacuum and the elementary charge, respectively.

We approximated Poisson shot noise by a Gaussian distribution and added its variance to that of the receiver noise. For a normalized optical partial sum $v \in \{v_{jb}^{(+)}, v_{jb}^{(-)}\}$ in either slot, the noisy normalized reading is

$$
\tilde{v} = v + \sqrt{\frac{v}{N_0} + \left(\frac{\sigma_{\text{rx}}}{N_0}\right)^2} \, \xi, \qquad \xi \sim \mathcal{N}(0,1).
\tag{7}
$$

We drew independent noise samples for the two slots and reused the same standardized samples in paired simulations across branch counts and launch powers. We quantized the noisy readings to 12 bits using equation (3) and the projection ranges calibrated on the WikiText-2 validation set. Readout rates of 25 and 250 MS/s per detector correspond to integration times of 20 and 2 ns, respectively. We assumed the same one-sided amplitude spectral density of white input current noise at both rates. Supplementary Note 4 and Supplementary Tables S4 and S5 give the optical link parameters and simulation settings.

## 6. Scheduling and estimation of decoding speed

We modelled single-sequence autoregressive decoding for Qwen3-0.6B and the 1.5B, 3B and 7B variants of Qwen2.5. For a weight matrix of dimensions $m_p \times k_p$ in projection $p$, we calculated the block count $R_p$ and the geometric utilization $\eta$ across all feed-forward projections using

$$
\begin{aligned}
R_p &= \left\lceil \frac{m_p}{C} \right\rceil \left\lceil \frac{k_p}{W} \right\rceil, \\
\eta &= \frac{\sum_p m_p \, k_p}{CW \sum_p R_p}.
\end{aligned}
\tag{8}
$$

Each block requires two readout slots. Geometric utilization is the ratio of valid weights to all available weight positions across the blocks. A position remains in the count even when its weight is masked in one of the two slots.

We represent activations and weights with 16 bits (2 bytes) per element. Each group of output rows shares one transfer of the activation vector. The two time slots reuse the same operands, and each chip generates its own sign mask. At effective array input bandwidth $B$, the input traffic for projection $p$ is $D_p$ and the minimum readout rate per detector needed to use the available bandwidth is $f_{s,\mathrm{req}}$. We compute these quantities as

$$
\begin{aligned}
D_p &= 2m_p k_p + 2k_p \left\lceil \frac{m_p}{C} \right\rceil, \\
f_{s,\mathrm{req}} &= \max_p \frac{2BR_p}{D_p}.
\end{aligned}
\tag{9}
$$

The input volume $D_p$ counts only the payload bytes for weights and activations. It excludes padding, protocol overhead and return traffic for the outputs.

Let $f_s$ denote the readout rate per detector. Assuming full overlap between data transfer and optical computation within each projection, we compute the total feed-forward projection time per token $t_{\mathrm{proj}}$, the decoding latency per token $t_{\mathrm{token}}$ and the decoding rate $S$ as

$$
\begin{aligned}
t_{\mathrm{proj}} &= \sum_p \max\left(\frac{D_p}{B}, \frac{2R_p}{f_s}\right), \\
t_{\mathrm{token}} &= t_{\mathrm{proj}} + t_{\mathrm{other}}, \\
S &= \frac{1}{t_{\mathrm{token}}}.
\end{aligned}
\tag{10}
$$

Here $t_{\mathrm{other}}$ accounts for the time outside the feed-forward linear projections that cannot be hidden by overlap, including computation, memory access, optoelectronic transfers and synchronization. All estimates use a batch size of 1 and exclude prefill. Figure 4a assumes 25 MS/s per detector. Figure 4c assumes a rate at least as high as the minimum in equation (9). Both use 5 ms per token for the remaining operations. The estimates in Fig. 5d and Fig. 5e assume 250 MS/s per detector. The two estimates in Fig. 5e use 1 ms and 0.5 ms per token for the remaining operations.

We calculated the maximum number of parallel output rows supported by independent modulation and shared activation modulation under the same MZI budget. Both designs reuse inputs within each row group and have the same optical power per branch, readout rate per detector and effective input bandwidth. Supplementary Note 5 and Supplementary Tables S6–S8 give the mapping parameters and the rationale for the array configurations, input bandwidths and digital backend latency budgets.

## Note

While preparing this manuscript, we became aware of two related studies. Wang et al. [40] used hardware–software co-design to distribute LLM inference across four optoelectronic computing cards. Hu et al. [41] assigned the error-sensitive parts of matrix–vector multiplication to a graphics processing unit and the remaining computation to a 4-bit photonic processor.

## Acknowledgements

This work was supported by the National Key R&D Program of China (2022YFA1404904) and the National Natural Science Foundation of China (grant nos. 12674381, 12234004 and 12404355).

## Conflict of Interest

The authors declare no conflict of interest.

## Data Availability Statement

The data supporting the findings of this study are available from the corresponding authors upon reasonable request.